\documentclass[aps,prl,reprint,floatfix]{revtex4-2}
\usepackage{amsmath,amssymb,graphicx,bm}
\usepackage[colorlinks=true,linkcolor=blue,citecolor=blue,urlcolor=blue]{hyperref}
\newcommand{\tr}{\operatorname{tr}}
\newcommand{\SU}{\mathrm{SU}}

\begin{document}
\title{Chern Numbers from Classical Snapshots}
\author{Yu-Hao Wan}
\email{wanyh@stu.pku.edu.cn}
\affiliation{International Center for Quantum Materials, School of Physics, Peking University, Beijing 100871, China}

\begin{abstract}
The Chern number $C$ fixes the quantized Hall conductance of a two-dimensional insulator. We predict that $|C|$ also governs a universal power law in a classical probability distribution after complete dephasing. The probability overlap between snapshots differing by a single-particle displacement decays with exponent $1/(|C|+1)$. We obtain this result for free-fermion Chern insulators whose occupation snapshots are constrained only by the total particle number. In a replica field theory, the quantum metric sets the bare stiffness, while $|C|$ sets the level of the proposed Wess--Zumino--Witten fixed point. Simulations of the Hofstadter and Qi--Wu--Zhang models support the predicted exponent. Quantum band topology can thus leave a universal long-range signature in purely classical data.
\end{abstract}
\maketitle

\textit{Introduction.}---Topological phases of matter are characterized by quantized invariants of their ground-state wave functions. In a two-dimensional Chern insulator, the integer Chern number $C$ of the occupied bands guarantees a quantized Hall conductance and gapless chiral edge modes~\cite{TKNN1982,Haldane1988,Hatsugai1993}. In optical lattices, the Chern number of a Hofstadter band has been measured through the transverse drift of an atomic cloud~\cite{Aidelsburger2015}. In modern quantum simulators such as quantum gas microscopes~\cite{Cheuk2015,GrossBakr2021,GasFerrer2026,Wang2604}, however, the most direct experimental output is not coherent transport, but repeated projective measurements of particle positions. Each measurement yields a classical occupation snapshot, discarding all wave-function phases and collapsing the ground state into a classical probability distribution. Because the bulk is gapped, ordinary density correlations are short-ranged; moreover, complex-conjugate states with opposite Chern numbers generate identical snapshot probabilities, erasing the sign of $C$ even with infinitely many measurements.

Although conventional linear observables in the gapped bulk appear featureless, the full classical distribution can still exhibit long-range structure. Recent studies of measured and dephased quantum states~\cite{Zhang2026Renyi} have shown that correlators depending nonlinearly on the snapshot probabilities---equivalently, on the completely dephased density matrix---can uncover hidden correlations invisible to ordinary density measurements~\cite{Lee2023,Lessa2025,Weinstein2025}. In particular, fully dephased quantum Hall states exhibit algebraic decay in such nonlinear correlators~\cite{Sarma2025,Wang2510,Sarma2609}. Can such purely classical correlations still encode the Chern number itself, or do they reflect only nonuniversal microscopic details?

\begin{figure}[tb]
 \centering
 \includegraphics[width=\columnwidth]{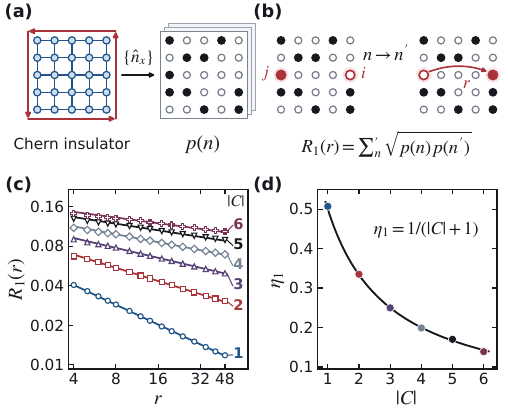}
 \caption{From occupation snapshots to a decay exponent.
 (a) Measuring the local occupation operators $\{\hat n_x\}$ yields a snapshot $n=\{n_x\}$ with probability $p(n)$. Filled and open circles denote $n_x=1$ and $0$, respectively.
 (b) Moving a particle from $j$ to $i$ over a distance $r$ maps $n$ to $n'$. The primed sum runs over snapshots $n$ with $n_j=1$ and $n_i=0$.
 (c) R\'enyi-1 correlations $R_1(r)$ in the Hofstadter model at system size $L=192$. Lines are guides with the predicted slope $-1/(|C|+1)$.
 (d) Exponents from finite-size scaling compared with Eq.~\eqref{eq:result}. Error bars show one standard error and are smaller than \mbox{the symbols}.}
 \label{fig:snap}
\end{figure}
In this Letter, we find that the magnitude of the Chern number survives in the classical occupation statistics as a universal power-law exponent. Consider a gapped two-dimensional free-fermion Chern insulator with $C\neq0$, measured in a local orbital basis where only the total particle number is fixed. We compare snapshots that differ by moving a single particle over a distance $r$. Their probability overlap, the R\'enyi-1 correlator $R_1(r)$, decays as
\begin{equation}
 R_1(r)\sim r^{-\eta_1},\qquad \eta_1=\frac{1}{|C|+1},
 \label{eq:result}
\end{equation}
giving $1/2$ for $|C|=1$ and $1/3$ for $|C|=2$. This form reflects distinct roles of geometry and topology. In our replica field theory, band geometry sets only the bare stiffness, whereas the Chern number fixes the quantized coefficient of a Wess--Zumino term. If the theory flows to the Wess--Zumino--Witten (WZW) fixed point at level $|C|$, the exponent depends on $|C|$ alone. Numerical simulations of Hofstadter bands with $|C|=1,\ldots,6$ support this prediction. We further compare two insulators with identical integrated quantum metric but $C=1$ and $C=0$: the former approaches the predicted power law, whereas the latter decays much faster.

\textit{Classical snapshots.}---Consider the ground state $|\Psi\rangle$ of a two-dimensional free-fermion Chern insulator. Measuring the occupation operator $\hat n_x=c_x^\dagger c_x$ at each local orbital $x$ yields a classical snapshot $n=\{n_x\}$, where $n_x\in\{0,1\}$ [Fig.~\ref{fig:snap}(a)]. Each snapshot occurs with probability $p(n)=|\langle n|\Psi\rangle|^2$. Since complete dephasing in the occupation basis leaves these probabilities unchanged, the dephased distribution can be sampled directly from the ground state without an additional dephasing step. To probe hidden long-range correlations in this classical distribution, we fix two orbitals $j$ and $i$ and pair each configuration $n$ having $n_j=1$ and $n_i=0$ with the configuration $n'$ obtained by relocating that single particle from $j$ to $i$ while leaving all other occupations unchanged [Fig.~\ref{fig:snap}(b)]. Summing the geometric mean of the paired probabilities defines the R\'enyi-1 correlator~\cite{Weinstein2025,Liu2025Wightman},
\begin{equation}
 R_1(i,j)=\sum_{n:\,n_j=1,\,n_i=0}\sqrt{p(n)p(n')}.
 \label{eq:r1}
\end{equation}
Thus $R_1$ is the classical fidelity overlap between two unnormalized distributions of the remaining occupations, one with the particle at $j$ and the other at $i$. This correlator has been used to diagnose strong-to-weak spontaneous symmetry breaking~\cite{Lessa2025} in mixed states~\cite{Weinstein2025,Liu2025Wightman}; here we use it to ask how the Chern number shapes the snapshot distribution. 
To test how $R_1$ depends on $|C|$, we first consider the Hofstadter model~\cite{Hofstadter1976} on a periodic $L\times L$ square lattice of unit spacing,
\begin{equation}
 H=-t\sum_{x,y}\big(c^\dagger_{x+1,y}c_{x,y}
  +e^{2\pi i x/q}c^\dagger_{x,y+1}c_{x,y}+\mathrm{H.c.}\big).
 \label{eq:hof}
\end{equation}
We set the nearest-neighbor hopping amplitude to $t=1$ and fix the flux per plaquette at $1/q=1/16$ of a flux quantum. We fill the lowest $|C|$ magnetic subbands to realize $|C|=1,\ldots,6$~\cite{TKNN1982}. The decay of $R_1(r)$ slows as $|C|$ increases [Fig.~\ref{fig:snap}(c)]. To extract the decay exponent, we fit $R_1\propto L^{-\eta_1}$ at fixed $r/L$ for $L=32,48,64,80,96$ [see Supplemental Material (SM)~\cite{SM}, Sec.~S3]. The fitted exponents agree well with $\eta_1=1/(|C|+1)$ [Fig.~\ref{fig:snap}(d)]. Why does the exponent take this simple form?

\begin{figure}[tb]
 \centering
 \includegraphics[width=\columnwidth]{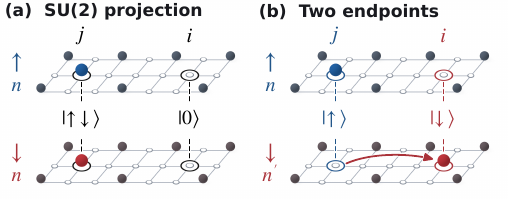}
 \caption{Two snapshots as a local singlet constraint.
 (a) When two snapshots agree, each orbital is empty in both copies or occupied in both. Both states are $\SU(2)$ singlets.
 (b) Moving a particle from $j$ to $i$ in the lower copy leaves one unpaired fermion at each endpoint. The arrows label the two copies.}
 \label{fig:projection}
\end{figure}

\textit{Replica field theory.}---The square root in Eq.~\eqref{eq:r1} complicates a direct field-theoretic treatment. We therefore begin with the R\'enyi-2 correlator, obtained by replacing the geometric mean with the product of the two probabilities and normalizing,
\begin{equation}
 R_2(i,j)=\frac{\sum_n' p(n)p(n')}{Z_2},\qquad
 Z_2=\sum_n p(n)^2 ,
 \label{eq:r2}
\end{equation}
where the prime restricts the sum to the same move $j\to i$ as in Eq.~\eqref{eq:r1}. The product $p(n)p(n')$ is the probability of observing $n$ and $n'$ in two independent measurements. Thus the numerator is the probability that the snapshots differ by the specified move, while $Z_2$ is the probability that they agree everywhere. We will use this construction to obtain the exponents at even orders and then propose a continuation to order one.

Consider first $Z_2$. As in doubled-state descriptions of decohered quantum states~\cite{Lee2023,Su2024,Su2408}, we represent the two measurements by two identical copies (replicas) of $|\Psi\rangle$ and regard the copy index as a pseudospin $\uparrow$ or $\downarrow$. At each orbital, agreement allows only $|0\rangle$ and $|\uparrow\downarrow\rangle$ [Fig.~\ref{fig:projection}(a)]. Both are pseudospin singlets, whereas the singly occupied states $|\uparrow\rangle$ and $|\downarrow\rangle$ form a spin-$1/2$ doublet. Matching the snapshots is therefore equivalent to projecting onto the singlet subspace at every orbital.

Averaging over all pseudospin rotations leaves each singlet unchanged, while the amplitudes of the doublet average to zero. The local projector is thus $P_x=\int_{\SU(2)}dg_x\,\hat U_x(g_x)$, where $\hat U_x$ rotates the pseudospin at orbital $x$ and $dg_x$ is the normalized Haar measure. Imposing the constraint independently at each orbital introduces a spatial field of rotations $g=\{g_x\}$. For $|\Psi_2\rangle=|\Psi\rangle^{\otimes 2}$, the matching probability becomes the partition function
\begin{equation}
 \begin{aligned}
 Z_2&=\langle\Psi_2|\prod_x P_x|\Psi_2\rangle
     =\int\mathcal Dg\,e^{-S[g]},\\
 e^{-S[g]}&=\langle\Psi_2|\prod_x\hat U_x(g_x)|\Psi_2\rangle ,
 \end{aligned}
 \label{eq:project}
\end{equation}
where $\mathcal Dg=\prod_x dg_x$.

In the numerator, we assign $n$ to the upper replica and $n'$ to the lower one [Fig.~\ref{fig:projection}(b)]. Moving a particle from $j$ to $i$ in the lower replica leaves an unpaired $\uparrow$ at $j$ and an unpaired $\downarrow$ at $i$. All other orbitals retain the same singlet constraint as in the denominator.

We therefore need only replace $P_j$ and $P_i$ by the corresponding single-occupancy projectors. By the orthogonality of $\SU(2)$ matrix elements (see SM~\cite{SM}, Sec.~S1), for $\sigma\in\{\uparrow,\downarrow\}$,
\begin{equation*}
 |\sigma\rangle\langle\sigma|
 =2\int_{\SU(2)}dg\,g_{\sigma\sigma}^*\,\hat U(g),
\end{equation*}
where $g_{\sigma\sigma}$ denotes the diagonal matrix element of $g\in\SU(2)$ in the $\{\uparrow,\downarrow\}$ basis. Each endpoint thus contributes a factor $2g_{\sigma\sigma}^*$ to the integrand in Eq.~\eqref{eq:project}. Using $(g_j)_{\uparrow\uparrow}^*=(g_j)_{\downarrow\downarrow}$, we obtain
\begin{equation}
 R_2(i,j)=4\left\langle
 (g_i)_{\downarrow\downarrow}^*(g_j)_{\downarrow\downarrow}
 \right\rangle_g ,
 \label{eq:endpoints}
\end{equation}
where $\langle\cdot\rangle_g$ denotes the average with weight $e^{-S[g]}/Z_2$. The nonlinear overlap of classical snapshot probabilities is thus exactly a two-point function of the replica field on the lattice.

We now evaluate the action $S[g]$ in Eq.~\eqref{eq:project}. Let $U$ be the matrix whose columns are the occupied single-particle eigenstates of the parent Hamiltonian. For two identical replicas, the corresponding matrix is $U_2=U\otimes I_2$, where $I_2$ is the $2\times2$ identity matrix in replica space. A local replica rotation transforms $U_2$ into $gU_2$, with $g=\bigoplus_x g_x$. Using the overlap formula for Slater determinants~\cite{RodriguezLaguna2020}, we obtain the exact lattice action
\begin{equation*}
 S[g]=-\ln\det(U_2^\dagger gU_2).
\end{equation*}
The same determinant structure arises in the color sector of Gutzwiller-projected parton wave functions~\cite{Wang2611}, with the replica index here playing the role of color.

Because only the total particle number is fixed, we assume that the long-distance behavior of $R_2$ is governed by a single slowly varying replica field $g(\mathbf r)$ shared by all orbitals within each unit cell. Following the gradient expansion of Ref.~\cite{Wang2611}, we obtain the leading terms of the two-dimensional Euclidean action (see SM~\cite{SM}, Sec.~S1),
\begin{equation}
 S[g]\simeq\frac{\bar g_{\mu\nu}}{2}\int d^2r\,
 \tr(\partial_\mu g^\dagger\partial_\nu g)
 +C\,\Gamma_{\rm WZ}[g],
 \label{eq:action}
\end{equation}
where $\tr$ denotes the trace over replica indices and repeated spatial indices $\mu,\nu\in\{x,y\}$ are summed. Both terms originate from the quantum geometric tensor of the occupied bands. Its symmetric part, integrated over the Brillouin zone, gives the quantum metric $\bar g_{\mu\nu}$, which determines the stiffness against spatial variations of the replica field. Its antisymmetric part gives the Chern number $C$, which fixes the coefficient of the purely imaginary Wess--Zumino (WZ) functional $\Gamma_{\rm WZ}[g]$ (see SM~\cite{SM}, Sec.~S1).

While the quantum metric can vary continuously within a topological phase, the WZ coefficient is quantized. After rescaling the spatial coordinates, the gradient coefficient becomes $\kappa/(8\pi)$, with bare stiffness $\kappa_0=4\pi\sqrt{\det\bar g}$ (where $\bar g$ is the $2\times2$ matrix with entries $\bar g_{\mu\nu}$). Positivity of the integrated quantum geometric tensor implies $\kappa_0\geq |C|$~\cite{PeottaTorma2015,OzawaMera2021}. The one-loop renormalization-group equation reads~\cite{Witten1984,Demulder2018}
\begin{equation}
 \frac{d\kappa}{d\ln L}=-2\left(1-\frac{C^2}{\kappa^2}\right).
 \label{eq:flow}
\end{equation}
For $\kappa_0>|C|$, the stiffness flows toward $\kappa^*=|C|$, independently of its initial value. Motivated by this flow, we assume that the common replica field flows to the $\SU(2)_{|C|}$ WZW fixed point. Within this picture, quantum geometry determines the initial stiffness, while topology fixes its infrared value.

We now return to the endpoint operators in Eq.~\eqref{eq:endpoints}. The action is invariant under independent global left and right rotations, $g\to h_Lg h_R^\dagger$, with $h_L,h_R\in\SU(2)$. The two indices of $g_{\downarrow\downarrow}$ therefore carry spin $1/2$ under the respective rotations, placing the endpoint operator in the $(1/2,1/2)$ representation of $\SU(2)_L\times\SU(2)_R$.

At the level-$k$ $\SU(2)_k$ WZW fixed point, a primary field with spin $s$ in both sectors has scaling dimension \mbox{$\Delta_s=2s(s+1)/(k+2)$}~\cite{KZ1984}. Assuming that the corresponding primary dominates the long-distance correlations, we obtain, for $s=1/2$ and $k=|C|$,
\begin{equation}
 R_2(r)\sim r^{-\eta_2},\qquad
 \eta_2=2\Delta_{1/2}=\frac{3}{|C|+2}.
 \label{eq:eta2}
\end{equation}

\begin{figure}[tb]
 \centering
 \includegraphics[width=\columnwidth]{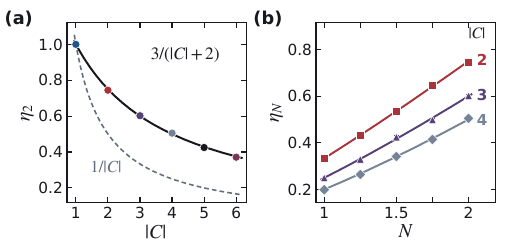}
 \caption{Tests of the replica theory in Hofstadter bands.
 (a) WZW exponent $3/(|C|+2)$ (solid) and upper bound $1/|C|$ on the Gaussian estimate (dashed).
 (b) Exponents at five R\'enyi orders compared with Eq.~\eqref{eq:etaN} (curves). Error bars show one standard error and are smaller than the symbols.}
 \label{fig:orders}
\end{figure}

\textit{Testing the replica theory.}---We first ask whether Gaussian density fluctuations alone can explain the observed power law, as in Laughlin states~\cite{Sarma2609}. Their long-wavelength covariance is set by the integrated quantum metric through the static structure factor at small wave vector $\mathbf q$, $S(\mathbf q)\simeq\bar g_{\mu\nu}q_\mu q_\nu$~\cite{OnishiFu2024,Tam2024,OnishiFu2025}, which gives the Gaussian estimate (see SM~\cite{SM}, Sec.~S2)
\[
 \eta_2^{\rm G}=\frac{1}{4\pi\sqrt{\det\bar g}}=\frac{1}{\kappa_0}\leq\frac{1}{|C|}.
\]
Non-Gaussian fluctuations are expected to raise the exponent above this estimate~\cite{Sarma2609}, but the Gaussian theory does not determine by how much. The WZW fixed point instead predicts a definite value, $3/(|C|+2)$, set by $|C|$ alone and consistent at $|C|=1$ with the slab gauge theory of Ref.~\cite{Sarma2610}. The two agree at $|C|=1$ when the bound is saturated, as in the lowest Landau level, but differ for every $|C|>1$: for $|C|=2$, the WZW value is $3/4$, whereas the Gaussian estimate is at most $1/2$. Figure~\ref{fig:orders}(a) tests this prediction at R\'enyi order two, without analytic continuation. For every $|C|>1$ studied, the numerical exponents lie above $1/|C|$ and closely follow Eq.~\eqref{eq:eta2}.

To return to the R\'enyi-1 exponent in Fig.~\ref{fig:snap}, we generalize the replica construction to arbitrary even $N$ by assigning the snapshot $n$ to half of the replicas and $n'$ to the other half, defining
\begin{equation}
 R_N(i,j)=\frac{\sum_n'[p(n)p(n')]^{N/2}}{\sum_n p(n)^N}.
 \label{eq:RN}
\end{equation}
As in the two-replica case, matching occupations away from the endpoints projects onto local $\SU(N)$ singlets. Only the replicas carrying $n'$ undergo the displacement $j\to i$. Thus orbital $j$ is occupied in the $N/2$ replicas carrying $n$, and orbital $i$ in the other $N/2$ replicas. Since the fermions at each endpoint share the same spatial orbital, Fermi statistics requires their state to be fully antisymmetric in the replica indices. Each endpoint thus carries the rank-$N/2$ antisymmetric representation of $\SU(N)$ (see SM~\cite{SM}, Sec.~S1). Assuming that the common replica field flows to the $\SU(N)_{|C|}$ WZW fixed point and that the corresponding primary field dominates, the exponent is $\eta_N=4C_2/(N+|C|)$, where $C_2=N(N+1)/8$ is the quadratic Casimir of this representation~\cite{KZ1984}. This gives
\begin{equation}
 R_N(r)\sim r^{-\eta_N},\qquad
 \eta_N=\frac{N(N+1)}{2(N+|C|)},
 \label{eq:etaN}
\end{equation}
which reduces to Eq.~\eqref{eq:eta2} at $N=2$.

Although the replica derivation applies strictly to even integers, Eq.~\eqref{eq:RN} defines a valid classical probability overlap for any real $N>0$, reducing directly to Eq.~\eqref{eq:r1} at $N=1$ since $\sum_n p(n)=1$. Analytically continuing Eq.~\eqref{eq:etaN} to $N=1$ yields $\eta_1=1/(|C|+1)$, matching Fig.~\ref{fig:snap}. Because the values at even $N$ alone do not uniquely fix an analytic continuation, we directly test Eq.~\eqref{eq:etaN} at noninteger orders between $N=1$ and $N=2$ by sampling the snapshot weights $p(n)^N$ (see SM~\cite{SM}, Sec.~S3). Figure~\ref{fig:orders}(b) shows that the exponents for $|C|=2,3$, and $4$ closely follow Eq.~\eqref{eq:etaN} over $1\le N\le2$.

\begin{figure}[tb]
 \centering
 \includegraphics[width=\columnwidth]{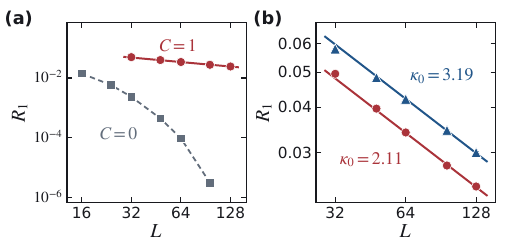}
 \caption{Topology versus geometry in the Qi--Wu--Zhang (QWZ) model. (a) $C=1$ and $C=0$ at the same integrated quantum metric, $\kappa_0=2.11$. (b) $C=1$ at two values of $\kappa_0$. Solid lines are guides with the predicted slope $-1/2$. The dashed line connects the $C=0$ points to guide the eye. $R_1$ is averaged over orbital pairs and three half-system displacements as in Fig.~\ref{fig:snap}(d). Error bars show one standard error and are smaller than the symbols.}
 \label{fig:qwz}
\end{figure}

\textit{Topology versus geometry.}---In nearly ideal Hofstadter bands, the bare stiffness $\kappa_0$ closely tracks $|C|$, so varying the Chern number also changes the band geometry. To determine which of the two controls the long-distance decay, we vary them separately in the Qi--Wu--Zhang (QWZ) model~\cite{QWZ2006},
\begin{equation}
 h(\mathbf k)=\sin k_x\,\sigma_x+\sin k_y\,\sigma_y+\lambda(m+\cos k_x+\cos k_y)\,\sigma_z ,
 \label{eq:qwz}
\end{equation}
where $\mathbf k=(k_x,k_y)$ is the crystal momentum, $\sigma_{x,y,z}$ are Pauli matrices acting on the two orbitals per unit cell, and the lower band is filled. The mass $m$ sets the Chern number, while varying $\lambda>0$ changes the quantum metric without changing $C$.

We first compare $(m,\lambda)=(1,3)$, which has $C=1$, with $(4,0.0852)$, which has $C=0$. Both have $\kappa_0=2.11$. The gradient terms in Eq.~\eqref{eq:action} are then identical, whereas the Wess--Zumino term is present only for $C=1$. As shown in Fig.~\ref{fig:qwz}(a), $R_1$ approaches the predicted $L^{-1/2}$ decay for $C=1$. For $C=0$, the decay steepens continuously with system size, consistent with an exponential and with a short-range-correlated phase of a trivial insulator~\cite{Sarma2609}. We then keep $m=1$ and increase $\lambda$ to $5$, which raises $\kappa_0$ to $3.19$ at fixed $C=1$. Figure~\ref{fig:qwz}(b) shows that the amplitude changes while the slope does not. Power-law fits for $L\ge64$ give $\eta_1=0.503\pm0.009$ for $\kappa_0=2.11$ and $0.491\pm0.007$ for $\kappa_0=3.19$, both consistent with the predicted $1/2$, whereas the Gaussian estimate $1/(2\kappa_0)$ would give $0.24$ and $0.16$. A single $|C|=2$ band at $\kappa_0=3.87$ likewise gives $\eta_1=0.329\pm0.008$ (see SM~\cite{SM}, Sec.~S3), consistent with $1/3$ and far above the Gaussian value $0.13$. The long-distance exponent therefore follows the Chern number rather than the integrated quantum metric.

\textit{Discussion.}---Our prediction could be tested with quantum gas microscopes, which directly record occupation snapshots. The key ingredients have been demonstrated separately: site-resolved imaging of fermions~\cite{Hartke2023} and a few-particle Hofstadter system~\cite{Leonard2023}. Direct counting of snapshot frequencies is impractical because the number of configurations grows exponentially with system size. Instead, $R_1$ can be estimated by averaging square roots of probability ratios over measured snapshots, using a learned Gaussian reference state that faithfully approximates the experimental distribution~\cite{Wang2604}. In a fermionic Hofstadter lattice at fixed flux $1/q$ with $q>6$, filling the lowest one, two, or three magnetic subbands should give decay exponents $1/2$, $1/3$, and $1/4$, respectively. The known band Chern numbers serve as a benchmark for the predicted scaling. A main challenge is to reach system sizes and temperatures that provide a sufficiently broad scaling regime.

Although occupation snapshots discard all wave-function phases, their classical probability distribution can retain a quantitative signature of quantum topology. More broadly, our replica theory suggests that quantum topology can govern the universality classes of nonlinear correlations in classical measurement statistics.

\textit{Acknowledgments.}---I thank Gen Yue for helpful discussions. This work was supported by the National Natural Science Foundation of China under Grant No. 124B2069. OpenAI's GPT-5.6 and GPT-6 models were used interactively to help refine theoretical arguments, check theoretical derivations, and optimize numerical code.
\bibliography{refs}

\begin{thebibliography}{35}%
\makeatletter
\providecommand \@ifxundefined [1]{%
 \@ifx{#1\undefined}
}%
\providecommand \@ifnum [1]{%
 \ifnum #1\expandafter \@firstoftwo
 \else \expandafter \@secondoftwo
 \fi
}%
\providecommand \@ifx [1]{%
 \ifx #1\expandafter \@firstoftwo
 \else \expandafter \@secondoftwo
 \fi
}%
\providecommand \natexlab [1]{#1}%
\providecommand \enquote  [1]{``#1''}%
\providecommand \bibnamefont  [1]{#1}%
\providecommand \bibfnamefont [1]{#1}%
\providecommand \citenamefont [1]{#1}%
\providecommand \href@noop [0]{\@secondoftwo}%
\providecommand \href [0]{\begingroup \@sanitize@url \@href}%
\providecommand \@href[1]{\@@startlink{#1}\@@href}%
\providecommand \@@href[1]{\endgroup#1\@@endlink}%
\providecommand \@sanitize@url [0]{\catcode `\\12\catcode `\$12\catcode
  `\&12\catcode `\#12\catcode `\^12\catcode `\_12\catcode `\%12\relax}%
\providecommand \@@startlink[1]{}%
\providecommand \@@endlink[0]{}%
\providecommand \url  [0]{\begingroup\@sanitize@url \@url }%
\providecommand \@url [1]{\endgroup\@href {#1}{\urlprefix }}%
\providecommand \urlprefix  [0]{URL }%
\providecommand \Eprint [0]{\href }%
\providecommand \doibase [0]{https://doi.org/}%
\providecommand \selectlanguage [0]{\@gobble}%
\providecommand \bibinfo  [0]{\@secondoftwo}%
\providecommand \bibfield  [0]{\@secondoftwo}%
\providecommand \translation [1]{[#1]}%
\providecommand \BibitemOpen [0]{}%
\providecommand \bibitemStop [0]{}%
\providecommand \bibitemNoStop [0]{.\EOS\space}%
\providecommand \EOS [0]{\spacefactor3000\relax}%
\providecommand \BibitemShut  [1]{\csname bibitem#1\endcsname}%
\let\auto@bib@innerbib\@empty
\bibitem [{\citenamefont {Thouless}\ \emph {et~al.}(1982)\citenamefont
  {Thouless}, \citenamefont {Kohmoto}, \citenamefont {Nightingale},\ and\
  \citenamefont {den Nijs}}]{TKNN1982}%
  \BibitemOpen
  \bibfield  {author} {\bibinfo {author} {\bibfnamefont {D.~J.}\ \bibnamefont
  {Thouless}}, \bibinfo {author} {\bibfnamefont {M.}~\bibnamefont {Kohmoto}},
  \bibinfo {author} {\bibfnamefont {M.~P.}\ \bibnamefont {Nightingale}},\ and\
  \bibinfo {author} {\bibfnamefont {M.}~\bibnamefont {den Nijs}},\ }\bibfield
  {title} {\bibinfo {title} {{Quantized Hall Conductance in a Two-Dimensional
  Periodic Potential}},\ }\href {https://doi.org/10.1103/PhysRevLett.49.405}
  {\bibfield  {journal} {\bibinfo  {journal} {Phys. Rev. Lett.}\ }\textbf
  {\bibinfo {volume} {49}},\ \bibinfo {pages} {405} (\bibinfo {year}
  {1982})}\BibitemShut {NoStop}%
\bibitem [{\citenamefont {Haldane}(1988)}]{Haldane1988}%
  \BibitemOpen
  \bibfield  {author} {\bibinfo {author} {\bibfnamefont {F.~D.~M.}\
  \bibnamefont {Haldane}},\ }\bibfield  {title} {\bibinfo {title} {{Model for a
  Quantum Hall Effect without Landau Levels: Condensed-Matter Realization of
  the ``Parity Anomaly''}},\ }\href
  {https://doi.org/10.1103/PhysRevLett.61.2015} {\bibfield  {journal} {\bibinfo
   {journal} {Phys. Rev. Lett.}\ }\textbf {\bibinfo {volume} {61}},\ \bibinfo
  {pages} {2015} (\bibinfo {year} {1988})}\BibitemShut {NoStop}%
\bibitem [{\citenamefont {Hatsugai}(1993)}]{Hatsugai1993}%
  \BibitemOpen
  \bibfield  {author} {\bibinfo {author} {\bibfnamefont {Y.}~\bibnamefont
  {Hatsugai}},\ }\bibfield  {title} {\bibinfo {title} {{Chern number and edge
  states in the integer quantum Hall effect}},\ }\href
  {https://doi.org/10.1103/PhysRevLett.71.3697} {\bibfield  {journal} {\bibinfo
   {journal} {Phys. Rev. Lett.}\ }\textbf {\bibinfo {volume} {71}},\ \bibinfo
  {pages} {3697} (\bibinfo {year} {1993})}\BibitemShut {NoStop}%
\bibitem [{\citenamefont {Aidelsburger}\ \emph {et~al.}(2015)\citenamefont
  {Aidelsburger}, \citenamefont {Lohse}, \citenamefont {Schweizer},
  \citenamefont {Atala}, \citenamefont {Barreiro}, \citenamefont
  {Nascimb{\`e}ne}, \citenamefont {Cooper}, \citenamefont {Bloch},\ and\
  \citenamefont {Goldman}}]{Aidelsburger2015}%
  \BibitemOpen
  \bibfield  {author} {\bibinfo {author} {\bibfnamefont {M.}~\bibnamefont
  {Aidelsburger}}, \bibinfo {author} {\bibfnamefont {M.}~\bibnamefont {Lohse}},
  \bibinfo {author} {\bibfnamefont {C.}~\bibnamefont {Schweizer}}, \bibinfo
  {author} {\bibfnamefont {M.}~\bibnamefont {Atala}}, \bibinfo {author}
  {\bibfnamefont {J.~T.}\ \bibnamefont {Barreiro}}, \bibinfo {author}
  {\bibfnamefont {S.}~\bibnamefont {Nascimb{\`e}ne}}, \bibinfo {author}
  {\bibfnamefont {N.~R.}\ \bibnamefont {Cooper}}, \bibinfo {author}
  {\bibfnamefont {I.}~\bibnamefont {Bloch}},\ and\ \bibinfo {author}
  {\bibfnamefont {N.}~\bibnamefont {Goldman}},\ }\bibfield  {title} {\bibinfo
  {title} {{Measuring the Chern number of Hofstadter bands with ultracold
  bosonic atoms}},\ }\href {https://doi.org/10.1038/nphys3171} {\bibfield
  {journal} {\bibinfo  {journal} {Nat. Phys.}\ }\textbf {\bibinfo {volume}
  {11}},\ \bibinfo {pages} {162} (\bibinfo {year} {2015})}\BibitemShut
  {NoStop}%
\bibitem [{\citenamefont {Cheuk}\ \emph {et~al.}(2015)\citenamefont {Cheuk},
  \citenamefont {Nichols}, \citenamefont {Okan}, \citenamefont {Gersdorf},
  \citenamefont {Ramasesh}, \citenamefont {Bakr}, \citenamefont {Lompe},\ and\
  \citenamefont {Zwierlein}}]{Cheuk2015}%
  \BibitemOpen
  \bibfield  {author} {\bibinfo {author} {\bibfnamefont {L.~W.}\ \bibnamefont
  {Cheuk}}, \bibinfo {author} {\bibfnamefont {M.~A.}\ \bibnamefont {Nichols}},
  \bibinfo {author} {\bibfnamefont {M.}~\bibnamefont {Okan}}, \bibinfo {author}
  {\bibfnamefont {T.}~\bibnamefont {Gersdorf}}, \bibinfo {author}
  {\bibfnamefont {V.~V.}\ \bibnamefont {Ramasesh}}, \bibinfo {author}
  {\bibfnamefont {W.~S.}\ \bibnamefont {Bakr}}, \bibinfo {author}
  {\bibfnamefont {T.}~\bibnamefont {Lompe}},\ and\ \bibinfo {author}
  {\bibfnamefont {M.~W.}\ \bibnamefont {Zwierlein}},\ }\bibfield  {title}
  {\bibinfo {title} {{Quantum-Gas Microscope for Fermionic Atoms}},\ }\href
  {https://doi.org/10.1103/PhysRevLett.114.193001} {\bibfield  {journal}
  {\bibinfo  {journal} {Phys. Rev. Lett.}\ }\textbf {\bibinfo {volume} {114}},\
  \bibinfo {pages} {193001} (\bibinfo {year} {2015})}\BibitemShut {NoStop}%
\bibitem [{\citenamefont {Gross}\ and\ \citenamefont
  {Bakr}(2021)}]{GrossBakr2021}%
  \BibitemOpen
  \bibfield  {author} {\bibinfo {author} {\bibfnamefont {C.}~\bibnamefont
  {Gross}}\ and\ \bibinfo {author} {\bibfnamefont {W.~S.}\ \bibnamefont
  {Bakr}},\ }\bibfield  {title} {\bibinfo {title} {{Quantum gas microscopy for
  single atom and spin detection}},\ }\href
  {https://doi.org/10.1038/s41567-021-01370-5} {\bibfield  {journal} {\bibinfo
  {journal} {Nat. Phys.}\ }\textbf {\bibinfo {volume} {17}},\ \bibinfo {pages}
  {1316} (\bibinfo {year} {2021})}\BibitemShut {NoStop}%
\bibitem [{\citenamefont {Gas-Ferrer}\ \emph {et~al.}(2026)\citenamefont
  {Gas-Ferrer}, \citenamefont {Rubio-Abadal}, \citenamefont {Buob},
  \citenamefont {Bezzo}, \citenamefont {H{\"o}schele},\ and\ \citenamefont
  {Tarruell}}]{GasFerrer2026}%
  \BibitemOpen
  \bibfield  {author} {\bibinfo {author} {\bibfnamefont {C.}~\bibnamefont
  {Gas-Ferrer}}, \bibinfo {author} {\bibfnamefont {A.}~\bibnamefont
  {Rubio-Abadal}}, \bibinfo {author} {\bibfnamefont {S.}~\bibnamefont {Buob}},
  \bibinfo {author} {\bibfnamefont {L.}~\bibnamefont {Bezzo}}, \bibinfo
  {author} {\bibfnamefont {J.}~\bibnamefont {H{\"o}schele}},\ and\ \bibinfo
  {author} {\bibfnamefont {L.}~\bibnamefont {Tarruell}},\ }\bibfield  {title}
  {\bibinfo {title} {{Spin-Resolved Microscopy of $^{87}\mathrm{Sr}$
  $\mathrm{SU}(N)$ Fermi-Hubbard Systems}},\ }\href
  {https://doi.org/10.1103/v9sh-cq7r} {\bibfield  {journal} {\bibinfo
  {journal} {Phys. Rev. X}\ }\textbf {\bibinfo {volume} {16}},\ \bibinfo
  {pages} {041042} (\bibinfo {year} {2026})}\BibitemShut {NoStop}%
\bibitem [{\citenamefont {Wang}\ \emph
  {et~al.}(2026{\natexlab{a}})\citenamefont {Wang}, \citenamefont {Kiely},
  \citenamefont {Tell}, \citenamefont {Obermeyer}, \citenamefont {Barendregt},
  \citenamefont {Bojovi{\'c}}, \citenamefont {Preiss}, \citenamefont {Sarma},
  \citenamefont {Franz}, \citenamefont {Fisher}, \citenamefont {Xu},\ and\
  \citenamefont {Bloch}}]{Wang2604}%
  \BibitemOpen
  \bibfield  {author} {\bibinfo {author} {\bibfnamefont {S.}~\bibnamefont
  {Wang}}, \bibinfo {author} {\bibfnamefont {T.~G.}\ \bibnamefont {Kiely}},
  \bibinfo {author} {\bibfnamefont {D.}~\bibnamefont {Tell}}, \bibinfo {author}
  {\bibfnamefont {J.}~\bibnamefont {Obermeyer}}, \bibinfo {author}
  {\bibfnamefont {M.}~\bibnamefont {Barendregt}}, \bibinfo {author}
  {\bibfnamefont {P.}~\bibnamefont {Bojovi{\'c}}}, \bibinfo {author}
  {\bibfnamefont {P.~M.}\ \bibnamefont {Preiss}}, \bibinfo {author}
  {\bibfnamefont {A.}~\bibnamefont {Sarma}}, \bibinfo {author} {\bibfnamefont
  {T.}~\bibnamefont {Franz}}, \bibinfo {author} {\bibfnamefont {M.~P.~A.}\
  \bibnamefont {Fisher}}, \bibinfo {author} {\bibfnamefont {C.}~\bibnamefont
  {Xu}},\ and\ \bibinfo {author} {\bibfnamefont {I.}~\bibnamefont {Bloch}},\
  }\href@noop {} {\bibinfo {title} {{Observation of Strong-to-Weak Spontaneous
  Symmetry Breaking in a Dephased Fermi Gas}}} (\bibinfo {year}
  {2026}{\natexlab{a}}),\ \Eprint {https://arxiv.org/abs/2604.16137}
  {arXiv:2604.16137} \BibitemShut {NoStop}%
\bibitem [{\citenamefont {Zhang}\ \emph {et~al.}(2026)\citenamefont {Zhang},
  \citenamefont {Hsieh}, \citenamefont {Kim},\ and\ \citenamefont
  {Zou}}]{Zhang2026Renyi}%
  \BibitemOpen
  \bibfield  {author} {\bibinfo {author} {\bibfnamefont {Y.}~\bibnamefont
  {Zhang}}, \bibinfo {author} {\bibfnamefont {T.~H.}\ \bibnamefont {Hsieh}},
  \bibinfo {author} {\bibfnamefont {Y.~B.}\ \bibnamefont {Kim}},\ and\ \bibinfo
  {author} {\bibfnamefont {Y.}~\bibnamefont {Zou}},\ }\bibfield  {title}
  {\bibinfo {title} {{Probing mixed-state phases on a quantum computer via
  Renyi correlators and variational decoding}},\ }\href
  {https://doi.org/10.1038/s41467-026-73814-6} {\bibfield  {journal} {\bibinfo
  {journal} {Nat. Commun.}\ }\textbf {\bibinfo {volume} {17}},\ \bibinfo
  {pages} {8047} (\bibinfo {year} {2026})}\BibitemShut {NoStop}%
\bibitem [{\citenamefont {Lee}\ \emph {et~al.}(2023)\citenamefont {Lee},
  \citenamefont {Jian},\ and\ \citenamefont {Xu}}]{Lee2023}%
  \BibitemOpen
  \bibfield  {author} {\bibinfo {author} {\bibfnamefont {J.~Y.}\ \bibnamefont
  {Lee}}, \bibinfo {author} {\bibfnamefont {C.-M.}\ \bibnamefont {Jian}},\ and\
  \bibinfo {author} {\bibfnamefont {C.}~\bibnamefont {Xu}},\ }\bibfield
  {title} {\bibinfo {title} {{Quantum Criticality Under Decoherence or Weak
  Measurement}},\ }\href {https://doi.org/10.1103/PRXQuantum.4.030317}
  {\bibfield  {journal} {\bibinfo  {journal} {PRX Quantum}\ }\textbf {\bibinfo
  {volume} {4}},\ \bibinfo {pages} {030317} (\bibinfo {year}
  {2023})}\BibitemShut {NoStop}%
\bibitem [{\citenamefont {Lessa}\ \emph {et~al.}(2025)\citenamefont {Lessa},
  \citenamefont {Ma}, \citenamefont {Zhang}, \citenamefont {Bi}, \citenamefont
  {Cheng},\ and\ \citenamefont {Wang}}]{Lessa2025}%
  \BibitemOpen
  \bibfield  {author} {\bibinfo {author} {\bibfnamefont {L.~A.}\ \bibnamefont
  {Lessa}}, \bibinfo {author} {\bibfnamefont {R.}~\bibnamefont {Ma}}, \bibinfo
  {author} {\bibfnamefont {J.-H.}\ \bibnamefont {Zhang}}, \bibinfo {author}
  {\bibfnamefont {Z.}~\bibnamefont {Bi}}, \bibinfo {author} {\bibfnamefont
  {M.}~\bibnamefont {Cheng}},\ and\ \bibinfo {author} {\bibfnamefont
  {C.}~\bibnamefont {Wang}},\ }\bibfield  {title} {\bibinfo {title}
  {{Strong-to-Weak Spontaneous Symmetry Breaking in Mixed Quantum States}},\
  }\href {https://doi.org/10.1103/PRXQuantum.6.010344} {\bibfield  {journal}
  {\bibinfo  {journal} {PRX Quantum}\ }\textbf {\bibinfo {volume} {6}},\
  \bibinfo {pages} {010344} (\bibinfo {year} {2025})}\BibitemShut {NoStop}%
\bibitem [{\citenamefont {Weinstein}(2025)}]{Weinstein2025}%
  \BibitemOpen
  \bibfield  {author} {\bibinfo {author} {\bibfnamefont {Z.}~\bibnamefont
  {Weinstein}},\ }\bibfield  {title} {\bibinfo {title} {{Efficient Detection of
  Strong-to-Weak Spontaneous Symmetry Breaking via the R\'enyi-1 Correlator}},\
  }\href {https://doi.org/10.1103/PhysRevLett.134.150405} {\bibfield  {journal}
  {\bibinfo  {journal} {Phys. Rev. Lett.}\ }\textbf {\bibinfo {volume} {134}},\
  \bibinfo {pages} {150405} (\bibinfo {year} {2025})}\BibitemShut {NoStop}%
\bibitem [{\citenamefont {Sarma}\ \emph {et~al.}(2025)\citenamefont {Sarma},
  \citenamefont {Bao}, \citenamefont {Myerson-Jain}, \citenamefont {Kiely},\
  and\ \citenamefont {Xu}}]{Sarma2025}%
  \BibitemOpen
  \bibfield  {author} {\bibinfo {author} {\bibfnamefont {A.}~\bibnamefont
  {Sarma}}, \bibinfo {author} {\bibfnamefont {Y.}~\bibnamefont {Bao}}, \bibinfo
  {author} {\bibfnamefont {N.}~\bibnamefont {Myerson-Jain}}, \bibinfo {author}
  {\bibfnamefont {T.}~\bibnamefont {Kiely}},\ and\ \bibinfo {author}
  {\bibfnamefont {C.}~\bibnamefont {Xu}},\ }\bibfield  {title} {\bibinfo
  {title} {{Effective conformal field theory generated from pure and dephased
  Chern insulator}},\ }\href {https://doi.org/10.1103/nn2m-w4vk} {\bibfield
  {journal} {\bibinfo  {journal} {Phys. Rev. B}\ }\textbf {\bibinfo {volume}
  {112}},\ \bibinfo {pages} {085130} (\bibinfo {year} {2025})}\BibitemShut
  {NoStop}%
\bibitem [{\citenamefont {Wang}\ \emph
  {et~al.}(2026{\natexlab{b}})\citenamefont {Wang}, \citenamefont {Fan},
  \citenamefont {Wang}, \citenamefont {Garratt},\ and\ \citenamefont
  {Altman}}]{Wang2510}%
  \BibitemOpen
  \bibfield  {author} {\bibinfo {author} {\bibfnamefont {Z.}~\bibnamefont
  {Wang}}, \bibinfo {author} {\bibfnamefont {R.}~\bibnamefont {Fan}}, \bibinfo
  {author} {\bibfnamefont {T.}~\bibnamefont {Wang}}, \bibinfo {author}
  {\bibfnamefont {S.~J.}\ \bibnamefont {Garratt}},\ and\ \bibinfo {author}
  {\bibfnamefont {E.}~\bibnamefont {Altman}},\ }\bibfield  {title} {\bibinfo
  {title} {{Fractional Quantum Hall States under Density Decoherence}},\ }\href
  {https://doi.org/10.1103/bw7c-y5dc} {\bibfield  {journal} {\bibinfo
  {journal} {Phys. Rev. X}\ }\textbf {\bibinfo {volume} {16}},\ \bibinfo
  {pages} {031074} (\bibinfo {year} {2026}{\natexlab{b}})}\BibitemShut
  {NoStop}%
\bibitem [{\citenamefont {Sarma}(2026)}]{Sarma2609}%
  \BibitemOpen
  \bibfield  {author} {\bibinfo {author} {\bibfnamefont {A.}~\bibnamefont
  {Sarma}},\ }\href@noop {} {\bibinfo {title} {{Strong-to-Weak Spontaneous
  Symmetry Breaking of Dephased Fermions}}} (\bibinfo {year} {2026}),\ \Eprint
  {https://arxiv.org/abs/2609.37965} {arXiv:2609.37965} \BibitemShut {NoStop}%
\bibitem [{\citenamefont {Liu}\ \emph {et~al.}(2025)\citenamefont {Liu},
  \citenamefont {Chen}, \citenamefont {Zhang}, \citenamefont {Zhou},\ and\
  \citenamefont {Zhang}}]{Liu2025Wightman}%
  \BibitemOpen
  \bibfield  {author} {\bibinfo {author} {\bibfnamefont {Z.}~\bibnamefont
  {Liu}}, \bibinfo {author} {\bibfnamefont {L.}~\bibnamefont {Chen}}, \bibinfo
  {author} {\bibfnamefont {Y.}~\bibnamefont {Zhang}}, \bibinfo {author}
  {\bibfnamefont {S.}~\bibnamefont {Zhou}},\ and\ \bibinfo {author}
  {\bibfnamefont {P.}~\bibnamefont {Zhang}},\ }\bibfield  {title} {\bibinfo
  {title} {{Diagnosing strong-to-weak symmetry breaking via Wightman
  correlators}},\ }\href {https://doi.org/10.1038/s42005-025-02199-7}
  {\bibfield  {journal} {\bibinfo  {journal} {Commun. Phys.}\ }\textbf
  {\bibinfo {volume} {8}},\ \bibinfo {pages} {274} (\bibinfo {year}
  {2025})}\BibitemShut {NoStop}%
\bibitem [{\citenamefont {Hofstadter}(1976)}]{Hofstadter1976}%
  \BibitemOpen
  \bibfield  {author} {\bibinfo {author} {\bibfnamefont {D.~R.}\ \bibnamefont
  {Hofstadter}},\ }\bibfield  {title} {\bibinfo {title} {{Energy levels and
  wave functions of Bloch electrons in rational and irrational magnetic
  fields}},\ }\href {https://doi.org/10.1103/PhysRevB.14.2239} {\bibfield
  {journal} {\bibinfo  {journal} {Phys. Rev. B}\ }\textbf {\bibinfo {volume}
  {14}},\ \bibinfo {pages} {2239} (\bibinfo {year} {1976})}\BibitemShut
  {NoStop}%
\bibitem [{SM()}]{SM}%
  \BibitemOpen
  \href@noop {} {}\bibinfo {note} {See Supplemental Material at [URL will be
  inserted by publisher] for details of the replica field theory, the Gaussian
  density approximation, and the numerical methods, which includes
  Ref.~\cite{Metropolis1953}.}\BibitemShut {Stop}%
\bibitem [{\citenamefont {Su}\ \emph {et~al.}(2024)\citenamefont {Su},
  \citenamefont {Myerson-Jain},\ and\ \citenamefont {Xu}}]{Su2024}%
  \BibitemOpen
  \bibfield  {author} {\bibinfo {author} {\bibfnamefont {K.}~\bibnamefont
  {Su}}, \bibinfo {author} {\bibfnamefont {N.}~\bibnamefont {Myerson-Jain}},\
  and\ \bibinfo {author} {\bibfnamefont {C.}~\bibnamefont {Xu}},\ }\bibfield
  {title} {\bibinfo {title} {{Conformal field theories generated by Chern
  insulators under decoherence or measurement}},\ }\href
  {https://doi.org/10.1103/PhysRevB.109.035146} {\bibfield  {journal} {\bibinfo
   {journal} {Phys. Rev. B}\ }\textbf {\bibinfo {volume} {109}},\ \bibinfo
  {pages} {035146} (\bibinfo {year} {2024})}\BibitemShut {NoStop}%
\bibitem [{\citenamefont {Su}\ \emph {et~al.}(2025)\citenamefont {Su},
  \citenamefont {Sarma}, \citenamefont {Bintz}, \citenamefont {Kiely},
  \citenamefont {Bao}, \citenamefont {Fisher},\ and\ \citenamefont
  {Xu}}]{Su2408}%
  \BibitemOpen
  \bibfield  {author} {\bibinfo {author} {\bibfnamefont {K.}~\bibnamefont
  {Su}}, \bibinfo {author} {\bibfnamefont {A.}~\bibnamefont {Sarma}}, \bibinfo
  {author} {\bibfnamefont {M.}~\bibnamefont {Bintz}}, \bibinfo {author}
  {\bibfnamefont {T.}~\bibnamefont {Kiely}}, \bibinfo {author} {\bibfnamefont
  {Y.}~\bibnamefont {Bao}}, \bibinfo {author} {\bibfnamefont {M.~P.~A.}\
  \bibnamefont {Fisher}},\ and\ \bibinfo {author} {\bibfnamefont
  {C.}~\bibnamefont {Xu}},\ }\bibfield  {title} {\bibinfo {title} {{Spin Liquid
  and Superconductivity Emerging from Steady States and Measurements}},\ }\href
  {https://doi.org/10.1103/pjs3-14cc} {\bibfield  {journal} {\bibinfo
  {journal} {Phys. Rev. Lett.}\ }\textbf {\bibinfo {volume} {135}},\ \bibinfo
  {pages} {050403} (\bibinfo {year} {2025})}\BibitemShut {NoStop}%
\bibitem [{\citenamefont {Rodriguez-Laguna}\ \emph {et~al.}(2020)\citenamefont
  {Rodriguez-Laguna}, \citenamefont {Robledo},\ and\ \citenamefont
  {Dukelsky}}]{RodriguezLaguna2020}%
  \BibitemOpen
  \bibfield  {author} {\bibinfo {author} {\bibfnamefont {J.}~\bibnamefont
  {Rodriguez-Laguna}}, \bibinfo {author} {\bibfnamefont {L.~M.}\ \bibnamefont
  {Robledo}},\ and\ \bibinfo {author} {\bibfnamefont {J.}~\bibnamefont
  {Dukelsky}},\ }\bibfield  {title} {\bibinfo {title} {{Efficient computation
  of matrix elements of generic Slater determinants}},\ }\href
  {https://doi.org/10.1103/PhysRevA.101.012105} {\bibfield  {journal} {\bibinfo
   {journal} {Phys. Rev. A}\ }\textbf {\bibinfo {volume} {101}},\ \bibinfo
  {pages} {012105} (\bibinfo {year} {2020})}\BibitemShut {NoStop}%
\bibitem [{\citenamefont {Wang}\ \emph
  {et~al.}(2026{\natexlab{c}})\citenamefont {Wang}, \citenamefont {Qi},\ and\
  \citenamefont {Song}}]{Wang2611}%
  \BibitemOpen
  \bibfield  {author} {\bibinfo {author} {\bibfnamefont {F.-J.}\ \bibnamefont
  {Wang}}, \bibinfo {author} {\bibfnamefont {Y.}~\bibnamefont {Qi}},\ and\
  \bibinfo {author} {\bibfnamefont {Z.-D.}\ \bibnamefont {Song}},\ }\href@noop
  {} {\bibinfo {title} {{A Fractional Chern Semimetal: Exact Wavefunction and
  Conformal Criticality}}} (\bibinfo {year} {2026}{\natexlab{c}}),\ \Eprint
  {https://arxiv.org/abs/2611.31234} {arXiv:2611.31234} \BibitemShut {NoStop}%
\bibitem [{\citenamefont {Peotta}\ and\ \citenamefont
  {T{\"o}rm{\"a}}(2015)}]{PeottaTorma2015}%
  \BibitemOpen
  \bibfield  {author} {\bibinfo {author} {\bibfnamefont {S.}~\bibnamefont
  {Peotta}}\ and\ \bibinfo {author} {\bibfnamefont {P.}~\bibnamefont
  {T{\"o}rm{\"a}}},\ }\bibfield  {title} {\bibinfo {title} {{Superfluidity in
  topologically nontrivial flat bands}},\ }\href
  {https://doi.org/10.1038/ncomms9944} {\bibfield  {journal} {\bibinfo
  {journal} {Nat. Commun.}\ }\textbf {\bibinfo {volume} {6}},\ \bibinfo {pages}
  {8944} (\bibinfo {year} {2015})}\BibitemShut {NoStop}%
\bibitem [{\citenamefont {Ozawa}\ and\ \citenamefont
  {Mera}(2021)}]{OzawaMera2021}%
  \BibitemOpen
  \bibfield  {author} {\bibinfo {author} {\bibfnamefont {T.}~\bibnamefont
  {Ozawa}}\ and\ \bibinfo {author} {\bibfnamefont {B.}~\bibnamefont {Mera}},\
  }\bibfield  {title} {\bibinfo {title} {{Relations between topology and the
  quantum metric for Chern insulators}},\ }\href
  {https://doi.org/10.1103/PhysRevB.104.045103} {\bibfield  {journal} {\bibinfo
   {journal} {Phys. Rev. B}\ }\textbf {\bibinfo {volume} {104}},\ \bibinfo
  {pages} {045103} (\bibinfo {year} {2021})}\BibitemShut {NoStop}%
\bibitem [{\citenamefont {Witten}(1984)}]{Witten1984}%
  \BibitemOpen
  \bibfield  {author} {\bibinfo {author} {\bibfnamefont {E.}~\bibnamefont
  {Witten}},\ }\bibfield  {title} {\bibinfo {title} {{Non-abelian bosonization
  in two dimensions}},\ }\href {https://doi.org/10.1007/BF01215276} {\bibfield
  {journal} {\bibinfo  {journal} {Commun. Math. Phys.}\ }\textbf {\bibinfo
  {volume} {92}},\ \bibinfo {pages} {455} (\bibinfo {year} {1984})}\BibitemShut
  {NoStop}%
\bibitem [{\citenamefont {Demulder}\ \emph {et~al.}(2018)\citenamefont
  {Demulder}, \citenamefont {Driezen}, \citenamefont {Sevrin},\ and\
  \citenamefont {Thompson}}]{Demulder2018}%
  \BibitemOpen
  \bibfield  {author} {\bibinfo {author} {\bibfnamefont {S.}~\bibnamefont
  {Demulder}}, \bibinfo {author} {\bibfnamefont {S.}~\bibnamefont {Driezen}},
  \bibinfo {author} {\bibfnamefont {A.}~\bibnamefont {Sevrin}},\ and\ \bibinfo
  {author} {\bibfnamefont {D.~C.}\ \bibnamefont {Thompson}},\ }\bibfield
  {title} {\bibinfo {title} {{Classical and quantum aspects of Yang--Baxter
  Wess--Zumino models}},\ }\href {https://doi.org/10.1007/JHEP03(2018)041}
  {\bibfield  {journal} {\bibinfo  {journal} {J. High Energy Phys.}\ }\textbf
  {\bibinfo {volume} {2018}}\bibinfo  {number} { (03)},\ \bibinfo {pages}
  {041}}\BibitemShut {NoStop}%
\bibitem [{\citenamefont {Knizhnik}\ and\ \citenamefont
  {Zamolodchikov}(1984)}]{KZ1984}%
  \BibitemOpen
\bibfield  {number} {  }\bibfield  {author} {\bibinfo {author} {\bibfnamefont
  {V.~G.}\ \bibnamefont {Knizhnik}}\ and\ \bibinfo {author} {\bibfnamefont
  {A.~B.}\ \bibnamefont {Zamolodchikov}},\ }\bibfield  {title} {\bibinfo
  {title} {{Current algebra and Wess-Zumino model in two dimensions}},\ }\href
  {https://doi.org/10.1016/0550-3213(84)90374-2} {\bibfield  {journal}
  {\bibinfo  {journal} {Nucl. Phys. B}\ }\textbf {\bibinfo {volume} {247}},\
  \bibinfo {pages} {83} (\bibinfo {year} {1984})}\BibitemShut {NoStop}%
\bibitem [{\citenamefont {Onishi}\ and\ \citenamefont
  {Fu}(2024)}]{OnishiFu2024}%
  \BibitemOpen
  \bibfield  {author} {\bibinfo {author} {\bibfnamefont {Y.}~\bibnamefont
  {Onishi}}\ and\ \bibinfo {author} {\bibfnamefont {L.}~\bibnamefont {Fu}},\
  }\bibfield  {title} {\bibinfo {title} {{Topological Bound on the Structure
  Factor}},\ }\href {https://doi.org/10.1103/PhysRevLett.133.206602} {\bibfield
   {journal} {\bibinfo  {journal} {Phys. Rev. Lett.}\ }\textbf {\bibinfo
  {volume} {133}},\ \bibinfo {pages} {206602} (\bibinfo {year}
  {2024})}\BibitemShut {NoStop}%
\bibitem [{\citenamefont {Tam}\ \emph {et~al.}(2024)\citenamefont {Tam},
  \citenamefont {Herzog-Arbeitman},\ and\ \citenamefont {Yu}}]{Tam2024}%
  \BibitemOpen
  \bibfield  {author} {\bibinfo {author} {\bibfnamefont {P.~M.}\ \bibnamefont
  {Tam}}, \bibinfo {author} {\bibfnamefont {J.}~\bibnamefont
  {Herzog-Arbeitman}},\ and\ \bibinfo {author} {\bibfnamefont {J.}~\bibnamefont
  {Yu}},\ }\bibfield  {title} {\bibinfo {title} {{Corner Charge Fluctuation as
  an Observable for Quantum Geometry and Entanglement in Two-Dimensional
  Insulators}},\ }\href {https://doi.org/10.1103/PhysRevLett.133.246603}
  {\bibfield  {journal} {\bibinfo  {journal} {Phys. Rev. Lett.}\ }\textbf
  {\bibinfo {volume} {133}},\ \bibinfo {pages} {246603} (\bibinfo {year}
  {2024})}\BibitemShut {NoStop}%
\bibitem [{\citenamefont {Onishi}\ and\ \citenamefont
  {Fu}(2025)}]{OnishiFu2025}%
  \BibitemOpen
  \bibfield  {author} {\bibinfo {author} {\bibfnamefont {Y.}~\bibnamefont
  {Onishi}}\ and\ \bibinfo {author} {\bibfnamefont {L.}~\bibnamefont {Fu}},\
  }\bibfield  {title} {\bibinfo {title} {{Quantum weight: A fundamental
  property of quantum many-body systems}},\ }\href
  {https://doi.org/10.1103/PhysRevResearch.7.023158} {\bibfield  {journal}
  {\bibinfo  {journal} {Phys. Rev. Research}\ }\textbf {\bibinfo {volume}
  {7}},\ \bibinfo {pages} {023158} (\bibinfo {year} {2025})}\BibitemShut
  {NoStop}%
\bibitem [{\citenamefont {Sarma}\ \emph {et~al.}(2026)\citenamefont {Sarma},
  \citenamefont {Xu},\ and\ \citenamefont {Wang}}]{Sarma2610}%
  \BibitemOpen
  \bibfield  {author} {\bibinfo {author} {\bibfnamefont {A.}~\bibnamefont
  {Sarma}}, \bibinfo {author} {\bibfnamefont {C.}~\bibnamefont {Xu}},\ and\
  \bibinfo {author} {\bibfnamefont {C.}~\bibnamefont {Wang}},\ }\href@noop {}
  {\bibinfo {title} {{Field Theory of the Gutzwiller Projection}}} (\bibinfo
  {year} {2026}),\ \Eprint {https://arxiv.org/abs/2610.27050}
  {arXiv:2610.27050} \BibitemShut {NoStop}%
\bibitem [{\citenamefont {Qi}\ \emph {et~al.}(2006)\citenamefont {Qi},
  \citenamefont {Wu},\ and\ \citenamefont {Zhang}}]{QWZ2006}%
  \BibitemOpen
  \bibfield  {author} {\bibinfo {author} {\bibfnamefont {X.-L.}\ \bibnamefont
  {Qi}}, \bibinfo {author} {\bibfnamefont {Y.-S.}\ \bibnamefont {Wu}},\ and\
  \bibinfo {author} {\bibfnamefont {S.-C.}\ \bibnamefont {Zhang}},\ }\bibfield
  {title} {\bibinfo {title} {{Topological quantization of the spin Hall effect
  in two-dimensional paramagnetic semiconductors}},\ }\href
  {https://doi.org/10.1103/PhysRevB.74.085308} {\bibfield  {journal} {\bibinfo
  {journal} {Phys. Rev. B}\ }\textbf {\bibinfo {volume} {74}},\ \bibinfo
  {pages} {085308} (\bibinfo {year} {2006})}\BibitemShut {NoStop}%
\bibitem [{\citenamefont {Hartke}\ \emph {et~al.}(2023)\citenamefont {Hartke},
  \citenamefont {Oreg}, \citenamefont {Turnbaugh}, \citenamefont {Jia},\ and\
  \citenamefont {Zwierlein}}]{Hartke2023}%
  \BibitemOpen
  \bibfield  {author} {\bibinfo {author} {\bibfnamefont {T.}~\bibnamefont
  {Hartke}}, \bibinfo {author} {\bibfnamefont {B.}~\bibnamefont {Oreg}},
  \bibinfo {author} {\bibfnamefont {C.}~\bibnamefont {Turnbaugh}}, \bibinfo
  {author} {\bibfnamefont {N.}~\bibnamefont {Jia}},\ and\ \bibinfo {author}
  {\bibfnamefont {M.}~\bibnamefont {Zwierlein}},\ }\bibfield  {title} {\bibinfo
  {title} {{Direct observation of nonlocal fermion pairing in an attractive
  Fermi-Hubbard gas}},\ }\href {https://doi.org/10.1126/science.ade4245}
  {\bibfield  {journal} {\bibinfo  {journal} {Science}\ }\textbf {\bibinfo
  {volume} {381}},\ \bibinfo {pages} {82} (\bibinfo {year} {2023})}\BibitemShut
  {NoStop}%
\bibitem [{\citenamefont {L{\'e}onard}\ \emph {et~al.}(2023)\citenamefont
  {L{\'e}onard}, \citenamefont {Kim}, \citenamefont {Kwan}, \citenamefont
  {Segura}, \citenamefont {Grusdt}, \citenamefont {Repellin}, \citenamefont
  {Goldman},\ and\ \citenamefont {Greiner}}]{Leonard2023}%
  \BibitemOpen
  \bibfield  {author} {\bibinfo {author} {\bibfnamefont {J.}~\bibnamefont
  {L{\'e}onard}}, \bibinfo {author} {\bibfnamefont {S.}~\bibnamefont {Kim}},
  \bibinfo {author} {\bibfnamefont {J.}~\bibnamefont {Kwan}}, \bibinfo {author}
  {\bibfnamefont {P.}~\bibnamefont {Segura}}, \bibinfo {author} {\bibfnamefont
  {F.}~\bibnamefont {Grusdt}}, \bibinfo {author} {\bibfnamefont
  {C.}~\bibnamefont {Repellin}}, \bibinfo {author} {\bibfnamefont
  {N.}~\bibnamefont {Goldman}},\ and\ \bibinfo {author} {\bibfnamefont
  {M.}~\bibnamefont {Greiner}},\ }\bibfield  {title} {\bibinfo {title}
  {{Realization of a fractional quantum Hall state with ultracold atoms}},\
  }\href {https://doi.org/10.1038/s41586-023-06122-4} {\bibfield  {journal}
  {\bibinfo  {journal} {Nature}\ }\textbf {\bibinfo {volume} {619}},\ \bibinfo
  {pages} {495} (\bibinfo {year} {2023})}\BibitemShut {NoStop}%
\bibitem [{\citenamefont {Metropolis}\ \emph {et~al.}(1953)\citenamefont
  {Metropolis}, \citenamefont {Rosenbluth}, \citenamefont {Rosenbluth},
  \citenamefont {Teller},\ and\ \citenamefont {Teller}}]{Metropolis1953}%
  \BibitemOpen
  \bibfield  {author} {\bibinfo {author} {\bibfnamefont {N.}~\bibnamefont
  {Metropolis}}, \bibinfo {author} {\bibfnamefont {A.~W.}\ \bibnamefont
  {Rosenbluth}}, \bibinfo {author} {\bibfnamefont {M.~N.}\ \bibnamefont
  {Rosenbluth}}, \bibinfo {author} {\bibfnamefont {A.~H.}\ \bibnamefont
  {Teller}},\ and\ \bibinfo {author} {\bibfnamefont {E.}~\bibnamefont
  {Teller}},\ }\bibfield  {title} {\bibinfo {title} {{Equation of State
  Calculations by Fast Computing Machines}},\ }\href
  {https://doi.org/10.1063/1.1699114} {\bibfield  {journal} {\bibinfo
  {journal} {J. Chem. Phys.}\ }\textbf {\bibinfo {volume} {21}},\ \bibinfo
  {pages} {1087} (\bibinfo {year} {1953})}\BibitemShut {NoStop}%
\end{thebibliography}%
\end{document}